# Physics-based Simulation and Patient-specific Modeling for Assessment of Candidacy and Device Selection in Transcatheter Closure of Sinus Venosus Defects

Ashley Koluda MS[1], Allison L. Tsao MD[2,3], Danish Vaiyani MD[2], Seda Aslan PhD[1], Jalaj Maheshwari MS[1], Julia Iacovella BS[1], Matthew Daemer BS[1], Kyle Sunderland MSc[4], Andras Lasso PhD[4], MaryTeresczuk MD[2], Kevin K. Whitehead MD PhD[2], Steve A. Maas PhD[5], Jeffrey A. Weiss PhD[5], Matthew J. Gillespie MD[2], Matthew A. Jolley MD[1,2]

[1]Department of Anesthesiology and Critical Care Medicine, Children's Hospital of Philadelphia, Philadelphia, 19104, PA, USA.

[2]Division of Cardiology, Department of Pediatrics, Children's Hospital of Philadelphia, Philadelphia, PA, 19104, USA.

[3]Division of Cardiovascular Medicine, Department of Medicine, Hospital of the University of Pennsylvania, Philadelphia, PA, USA.

[4]Laboratory for Percutaneous Surgery, School of Computing, Queen’s University, Kingston, Ontario, Canada.

[5]Scientific Computing and Imaging Institute, University of Utah, Salt Lake City, 84112, UT, USA.

**Word Count**: 5634

**Corresponding Author:**
Matthew Jolley
Children’s Hospital of Philadelphia
3401 Civic Center Blvd
Philadelphia, PA 19104
Phone 215-280-5643
Email: JOLLEYM@email.chop.edu

**Declaration of Interests**:
Dr. Gillespie has served as a consultant and proctor for Medtronic. All other authors do not have any disclosures to report.

**Funding Statement**:
This work was supported by NIH 1R01HL153166, The Children’s Hospital of Philadelphia (CHOP) Pediatric Valve Center, the Cora Topolewski Fund at CHOP Pediatric Valve Center, Additional Ventures, and the CHOP Research Institute.

**Ethics and Patient Consent Statement:**
This retrospective study was approved by the institutional review board at The Children’s Hospital of Philadelphia. The need for informed consent was waived, and Health Insurance Portability and Accountability Act compliance was ensured.

**Abstract** (max 250 words):

**Background:** Sinus venosus atrial septal defects (SVASD) with partial anomalous pulmonary venous return (PAPVR) present complex anatomy that challenges repair strategy planning. A workflow introducing physics-informed modeling to medical image segmentation and device placement may enhance procedural evaluation.

**Methods:** We developed a multimodality workflow using cardiac magnetic resonance (CMR) or computed tomography (CT) for patient-specific 3D model segmentation, and virtual placement of deformable and image-derived devices within custom modules in SlicerHeart. Four SVASD/PAPVR patients underwent modeling, with two receiving transcatheter repair. A preliminary finite element (FE) simulation of the Harmony TPV22 frame was performed for three patients.

**Results:** Patient-specific models successfully delineated anomalous pulmonary vein (PV) pathways with CMR providing more reliability than CT. Virtual device placement and FE simulation identified feasibility for transcatheter repair. Post-procedural imaging in two cases showed agreement with pre-procedural modeling.

**Conclusions:** The presented integrated modeling approach supports transcatheter repair decision making. As imaging and computational tools advance, this strategy may improve planning and broaden applicability of transcatheter repair for SVASD/PAPVR.

**Abbreviations** (max 10)**:**

CMR - Cardiac magnetic resonance

CT - Computed Tomography

DICOM - Digital Imaging and Communications in Medicine

FEM - Finite element method

PAPVR - Partial anomalous pulmonary venous return

PV - Pulmonary vein

RA - Right atrium

SVC - Superior vena cava

SVASD - Sinus venosus atrial septal defect

# Introduction

Transcatheter closure of sinus venosus atrial septal defects (SVASDs), a subset of atrial septal defects, represents a relatively recent advancement in the field of structural heart interventions [1]. Traditionally, SVASDs—particularly those involving partial anomalous pulmonary venous return (PAPVR)—have been managed surgically due to their complex and variable anatomical features and their close proximity to the superior vena cava (SVC) [2]. However, innovations in imaging techniques and device technology have paved the way for a catheter-based approach in selected patients [3], [4], [5], [6]. This shift offers the potential for reduced procedural morbidity, shorter hospital stays, and reduced recovery times compared to open-heart surgery [5].

Early efforts in transcatheter closure of SVASDs were limited by the lack of suitable devices and imaging capabilities to clearly delineate the defect’s relationship to nearby structures [7]. The development and refinement of covered stent techniques, particularly the use of custom-modified or commercially available covered stents to redirect anomalous pulmonary venous flow, have enabled successful closures in anatomically appropriate cases [8]. Patient selection is critical and typically relies on advanced multimodality imaging, including transesophageal echocardiography, cardiac computed tomography imaging (CT), and/or cardiac magnetic resonance (CMR) imaging, to ensure favorable anatomy for transcatheter repair [9]. In addition, physics-based simulation of device implant may help further advance assessment of patient candidacy and device selection, but has not yet been explored in this population [10].

In this series, we present our current imaging and computational modeling workflows for assessing the suitability of transcatheter closure in patients with SVASD and PAPVR. We describe our experience using CT and CMR datasets for anatomical visualization and segmentation and illustrate how patient-specific modeling tools, including virtual device placement and physics-based simulation, can be incorporated into procedural planning for emerging balloon-expandable and self-expanding devices [11], [12]. Our aim is to demonstrate the feasibility of these approaches and highlight the novel application of FEM to this population. Together these tools may offer valuable insights into approaches to both procedural planning and device–anatomy interaction, contributing to the evolving paradigm of patient-specific modeling to support patient candidacy and successful delivery of transcatheter interventions.

# Methods

This retrospective study was approved by the institutional review board at The Children’s Hospital of Philadelphia. The need for informed consent was waived, and Health Insurance Portability and Accountability Act compliance was ensured. The modeling workflow utilized is displayed in **Central Illustration**.

## *Image Acquisition*

CMR images were performed on a 1.5 Tesla Siemens Avanto Fit scanner (Siemens Healthineers, Erlangen, Germany). Ferumoxytol (AMAG Pharmaceuticals, Waltham, MA, USA) contrast enhanced angiography was performed consisting of 3D whole-heart imaging with an inversion recovery gradient echo sequence using image-based navigation and a variable-density Cartesian spiral-like profile order trajectory with imaging parameters of flip angle 25 degrees, echo time 1.32-1.59 ms, repetition time 257-342 ms, isotropic resolution of 1 mm and field of view 260-280 mm.

In Patients 1 and 2, CT scans were performed on a GE Revolution Apex and GE Discovery 750HD scanner (GE HealthCare, Chicago, IL) with CT bolus tracking, ECG gating, coverage over the region of interest, tube potential 80-140 kV, 0.625 mm resolution with Iohexol contrast (GE HealthCare, Chicago, IL). Delayed phase images were acquired.

Patients 3 and 4 underwent repeat CT scans following transcatheter intervention primarily for pulmonary venous pathway patency; however, additional indications included evaluation of coronary arteries in Patient 3 and right ventricular function and volume in Patient 4. These were performed on a Siemens Somatom Drive and Force CT scanner respectively, with bolus tracking, ECG gating, tube potential 70-100 kV, and 0.75-1.0 mm resolution using Iopamidol contrast (Bracco Healthcare, Milan, Italy).

### *Model Creation*

CT or CMR images were imported into 3D Slicer software in Digital Imaging and Communications in Medicine (DICOM) format [13], [14]. Segmentations were generated by first using the threshold paint tool in the Segment Editor module to create a segmentation of the blood pool. This generated a segmentation including all voxels in a set range of Hounsfield units. From there, precise, manual adjustments using the paintbrush and eraser tools were made around the SVC and anomalous PVs to ensure they were correctly rendered in the 3D model.

Once the blood pool was complete, the hollow tool, also within the Segment Editor module, was used to create a heart shell model. The surface of the blood pool was designated as the inside surface of the heart shell and assigned a thickness of 3mm to represent the myocardium. The anatomy surrounding the defect was once again checked and adjusted as needed.

In all stages, manual editing was limited and mainly used to clean up thresholding artifacts, remove isolated voxels, and smooth boundaries. These edits were not used to alter patient anatomy or manually reconstruct venous pathways that were not clearly identifiable on the underlying imaging. All models were reviewed with an attending cardiologist to ensure accuracy.

### *Virtual Device Placement*

Preconfigured and customizable devices are available within the SlicerHeart Cardiac Device Simulator [13], [14]. This library includes devices that can be configured to resemble both a collection of multiple covered stents or to mimic the outer shape of self-expanding devices such as the Harmony TPV22 valve (Medtronic, Minneapolis, MN, USA). Three device types from the Cardiac Device Simulator module are used in this study.

The first is a custom, deformable covered stent model **(Figure 1A)**. Once selected, this device can be dimensionally adjusted and moved freely in 3D space to place it in the desired location on the anatomical model [15], [16]. The mesh frame can be deformed to visually simulate a seal at the proximal and distal ends.

The second is a modified Harmony TPV22 **(Figure 1B)**, which has been recently implemented as a route for transcatheter repair for SVASDs [12]. The model for this device was created in computer-aided design (CAD) software aided by unconstrained CT images of the TPV22 and measurements specified in device documentation [10]. These static models are realistic image-derived models but cannot be dimensionally modified like the custom covered stent model.

The third is a representation of a balloon expandable covered CP stent (NuMED for Children, Windermere, FL) (Figure 1C). It is modeled as a basic cylinder that, similar to the custom covered stent, can be dimensionally modified; however, its design is constrained to predefined 8-zig and 10-zig configurations that reflect commercially available stent geometries. Using the custom-made Foreshortening Device Simulator module, this stent decreases in length as it undergoes radial expansion, consistent with manufacturer specifications. The workflow of this is demonstrated in Video 1.

### *Physics-based Simulation of Device Deployment*

In addition to basic placement, we also performed finite element modeling of TPV22-like device deployment.

Virtual device placement can provide a preliminary visualization of how a device will align within the SVC and across the anomalous PVs, but it does not offer a complete understanding. Because the virtual stent is unconstrained, it cannot capture how patient-specific anatomy will alter device geometry during deployment, nor can it represent stent-vessel interactions. The finite element method (FEM) addresses this gap by enabling dynamic simulation of cardiovascular intervention. FEM has been successfully applied in other transcatheter repair methodologies [10], [17] while saving time and resources from 3D-printing based physical simulations [18], [19].

A preliminary FEM simulation was developed for the self-expansion of a Harmony TPV22 frame using the open source FEM software FEBio [20], analogous to our recently described workflow for transcatheter pulmonary valve deployment [10]. Briefly, patient-specific geometries from segmentation were cropped into smaller portions only containing the SVC, pulmonary veins, and upper portions of the atria to capture the SVASD. The Harmony TPV22 frame was placed using the SVC centerline extracted using the TPVR Simulation module in SlicerHeart. The device was moved up and down the vessel centerline to be placed properly in the SVC-Right atrium (RA) junction by the clinical modeler. Placement was reviewed by a clinician. Both the vessel and device geometries were exported from Slicer as VTK files and imported into FEBio. The nitinol TPV22 was represented by an isotropic elastic material model, detailed in our previous workflow [8]. In this work, we chose to represent the SVC as a rigid body to prioritize characterization of device deformation within the vessel lumen rather than vessel wall mechanics, such as stress and strain, which were beyond the scope of the current analysis. While a rigid representation was sufficient for this purpose, the SVC may alternatively be modeled using a compliant material model, similar to our previous workflow [10]. The simulation has two analysis steps. The first captures the compression of the device via the application of an axial body load, mimicking its fitting into the catheter delivery system. The second step captures the staged deployment of the stent in the vessel: distal followed by proximal release of the axial load **(Figure 2)**. Contact between the vessel and the TPV22 was modeled using a contact potential formulation [21]. Boundary conditions were added onto the central nodes of the stent to prevent it from sliding along the z-axis, and the vessel was fixed in place.

## Results: *Patient Cases*

A series of four SVASD patients were screened for transcatheter repair at the Children’s Hospital of Philadelphia. Patient-specific virtual 3D models were created for all cases, two from CMR imaging, and two from CT imaging, and virtual device placement was performed in each. Additional views of the patient modeling are included in Supplemental Figure S1. Demonstration of the device foreshortening for each patient case is included in Supplemental Figure S2.

### *Patient 1 (14800-02443)*

An 11-year-old asymptomatic male presented for evaluation of a murmur. Echocardiogram raised concern for a sinus venosus atrial septal defect and evidence of right heart dilation. The right upper pulmonary vein was not well visualized on transthoracic echocardiogram and so the patient was referred for advanced imaging. CMR imaging demonstrated that the right upper and middle PVs returned drained into the SVC at multiple levels including the SVC-RA junction and at the level of the right upper pulmonary artery.

From the modeling **(Figure 3, Video 2)**, the patient was not considered a candidate for cardiac catheterization intervention, primarily due to superior branches of the right upper PV entering the SVC above the level of the right pulmonary artery precluding transcatheter intervention. He was referred for surgical repair via a 2-patch technique.

### *Patient 2 (14800-02598)*

An 8-year-old male presented with pre-syncopal symptoms with exertion. Echocardiography demonstrated a superior SVASD with the drainage of the right upper and middle PVs not seen; this was felt to be unrelated to his presenting symptoms. CMR demonstrated SVASD with the right upper vein draining into the SVC and the right middle PV straddling the SVASD.

His modeling demonstrated that transcatheter repair was feasible, but the family was advised to delay transcatheter attempts until he was older to facilitate success **(Figure 4, Video 3)**. His parents elected to pursue surgical repair via a two-patch technique which was performed without complication.

### *Patient 3* (*14800-02548)*

A 72-year-old male with a history of myocardial infarction status post coronary artery stent angioplasty and secundum atrial septal defect status post device closure presented due to new onset dyspnea on exertion. Modeling from a CT scan demonstrated a SVASD with the right upper PV returning to the SVC **(Figure 5, Video 4)**. He underwent placement of a modified Harmony TPV 22mm covered stent with a 26x6 CP covered stent placed superiorly as an anchor. A post-procedural CT showed stable stent placement and patency of the pulmonary venous pathway, which was subsequently modeled to for comparison to the initial model **(Figure 6)**. He continued to have symptoms of angina, likely due to worsening coronary artery disease management in the setting of increased left ventricular loading following reversal of his large shunt.

### *Patient 4 (14800-02465)*

A 41-year-old female with a history of a murmur in childhood presented after a CT scan performed after a fall demonstrated right ventricular dilation; subsequent modeling from CT demonstrated a SVASD with the right upper PV draining into the SVC **(Figure 7, Video 5)**. She underwent successful transcatheter repair with a modified Harmony TPV22 stent anchored superiorly with a 20mm x 3.5cm covered CP stent and 36mm LD Max stent with no complications. A follow-up CT scan was performed to assess the quality of repair and quantification of right ventricular size and function. This imaging was used to generate a post-procedural model **(Figure 8)** for comparison with the initial modeling results.

### *FEM*

An FEM simulation of the TPV22 deployment was performed for Patients 2, 3, and 4. Simulation was not performed for Patient 1 as pre-procedural modeling indicated that this patient was not a suitable candidate for transcatheter repair. For each simulation, patient whole-heart models were cropped to only include the SVC, RA, and PVs for stent deployment. The resulting deformed stent, constrained by the patient-specific anatomy, is shown in **Figure 9** and **Video 6**.

## Discussion

In this case series of four patients with SVASD and PAPVR, we demonstrate a modeling workflow combining multimodality imaging, patient-specific 3D model generation, virtual placement of covered stent devices, and physics-informed simulation to evaluate the feasibility of transcatheter repair with self-expanding devices. Given the small sample size and heterogenous anatomy, the findings should be interpreted primarily as a demonstration of feasibility rather than evidence of clinical effectiveness and outcomes.

Across all patients, the modeling pipeline successfully delineated the anomalous venous pathways, enabled device strategy evaluation, and provided additional mechanistic insight into expected device-vessel interactions. In two patients, transcatheter repair was ultimately performed. Both patients underwent repeat CT scans following this and modeling of this imaging demonstrated congruence with pre-procedural modeling **(Figures 6 and 8)** supporting the clinical utility of modeling. While these findings provide preliminary support for the potential clinical value of patient-specific modeling, larger studies would be necessary to establish its accuracy and impact on clinical decision-making.

3D-modeling is particularly important in SVASD/PAPVR due to the complexity and heterogeneity of the anatomy, which spans a wide spectrum across pediatric and adult patients. In this context, modeling provides critical insight into two key anatomic considerations: accurate characterization of SVC-RA junction size and assessment of pulmonary venous pathway patency. The combination of CMR- or CT-derived models with customizable virtual devices provided a reproducible method for assessing landing zone suitability, baffle patency, and other constraints required for a successful repair.

In the context of balloon-expandable devices, which are used in most of these repairs, the stent imposes its own geometry on the vessel, making concepts such as dynamic frame compression and contact areas less applicable, deeming a solid-mechanics simulation unnecessary in this setting. For this reason, the Foreshortening Device Simulator module has been added into 3D Slicer and allows for a static simulation of balloon-expandable covered stents such as the CP stent. The stent length is automatically adjusted accordingly as the diameter is increased, or when the device is expanded, allowing for a rapid, clinically practical assessment of device fit and final placement after expansion.

Virtual device placement alone cannot account for device deformation or contact forces, in the context of self-expanding nitinol frames, as the surrounding anatomy deforms the device. Integrating FEM simulation can enable dynamic assessment of frame compression, staged deployment, and areas of high or low contact between the vessel and the device. Our work demonstrates an initial step toward this capability and is consistent with emerging literature demonstrating that physics-based modeling provides insight beyond static imaging and may serve as an important tool in procedural planning for transcatheter congenital heart interventions [10], [17].

Prior studies have investigated modeling strategies for SVASD using virtual reality (VR) platforms [22], [23] and 3D-printed models [18], [19], [24] to aid surgical or transcatheter planning. This is especially important as complications during transcatheter intervention have been reported [25], [26]. These methods provide important spatial insight but have practical limitations. VR requires specialized hardware that is often constrained to one location and relies on static imaging and models, while physical models can be costly and time-consuming to manufacture, and cannot represent stent-vessel interaction metrics given the differences in deformation between printed material and *in vivo* tissue.

Our approach expands on these foundations by integrating device simulation within the modeling pipeline, consistent with the directions of modern computational planning tools for transcatheter interventions. It is important to note that this modeling workflow is not intended for routine repair or the highly experienced clinician who can facilitate decision making from the medical images alone, but for particularly complex cases in which the clinician cannot confidently delineate anatomy from the images. Our aim is to present a step in the direction of simulation from visualization as the field of cardiac modeling heads in that direction. Although the present FEM simulations employ a rigid-wall assumption, which prevented us from quantifying stress, strain, or contact forces, this framework establishes a foundation for future incorporation of compliant vessel material models, as demonstrated in a different patient population [10].

## *Imaging Technique*

There is ongoing debate on the best image modality selection for various indications in cardiology [27], [28]. CT imaging remains the predominate imaging modality for pre-procedural assessment of patients with SVASD/PAPVR due to its high spatial resolution [28] and established role in clinical practice. Whereas prior SVASD modeling workflows have largely depended on CT, our multimodality experience highlights the strengths of ferumoxytol-enhanced CMR and found that it is well-suited in modeling complex anatomy.

Despite its widespread use, we have found specific technical considerations that may limit accurate modeling in more complex anatomies. CT contrast requires sufficient time to disperse evenly throughout the cardiac chambers and create a homogeneous blood pool. Early image acquisition may result in beam hardening artifact in the SVC due to a high concentration of contrast, rendering the vessel unnaturally and unevenly bright **(Figure 10)**. Additionally, anomalous pulmonary veins are not well opacified, further hindering accurate delineation of anatomy. While delayed phase imaging can mitigate this, the timing of image acquisition can be challenging and the blood pool contrast is often lower than in CMR, making differentiation of blood from tissue more difficult. This may limit differentiation of anomalous pulmonary veins from the SVC, pulmonary artery branches and the azygous vein. Visualization of the specific challenges faced when modeling SVASD is shown in Supplemental Figure S3.

These complexities are challenging for automatic segmentation techniques, which are prone to error when presented with limited contrast between adjacent structures. In cases where image quality is compromised–such as by beam hardening artifact–a greater degree of manual segmentation becomes necessary. This process is labor-intensive, time-consuming, and may introduce a higher risk of error in the model. Ultimately, the quality of imaging drives both the quality and clinical utility of modeling.

Ferumoxytol-enhanced CMR is our preferred modality for modeling complex anatomy such as that of SVASD/PAPVR due to its homogenous opacification of the blood pool and additional benefit of avoiding radiation exposure [27]. Furthermore, ferumoxytol contrast allows for near-CT quality. Finally, if imaging is of poor quality, CMR imaging can be repeated during the same study without reduction in image quality. While high-quality CT images remain suitable for generating 3D models, CMR can serve as an effective alternative for patient-specific modeling in this population. As imaging technologies and acquisition protocols continue to evolve, both CT and CMR will likely remain valuable tools whose utility depends on the specific clinical scenario and institutional practice preferences.

## *Future Work*

While our work presents a novel framework for modeling transcatheter repair for SVASD and PAPVR, limitations and opportunities for future work remain. First, the simulated vessel is assumed to be a rigid body to focus on visualization of device deformation. Future work would explore utilizing a distensible material model for the vessel walls to provide a more accurate simulation and understanding of the vessel wall mechanics. This work can also drive development of new devices and stents.

The simulation's contact formulation presents another area for refinement. We used contact potential [21] which prevents two surfaces from touching by adding a small repulsive force when they get too close. This approach avoids overlapping surfaces but creates a small artificial gap between the stent and the vessel wall. Exploration of penetration-based or constraint-based contact models could lead to eliminating this gap. When combined with compliant vessel properties, such improvements would enable more accurate quantification of contact area, stress, and strain which are metrics that are essential for evaluating procedural feasibility.

Another limitation, shared by most solid-mechanics simulations, is their substantial computational cost. These simulations often require considerable time for model preparation, parameter tuning, and computation, making them less compatible with the rapid timelines of clinical decision-making. Future work will investigate the usage of GPU-accelerated simulation frameworks to reduce computational costs. Exploration of novel geometric methods may help address this limitation. Developed as a part of the static cardiovascular modeling workflow, SDFStent [29] can rapidly generate deformed vessel geometries based on pre-determined device dimensions. This has yet to be applied to SVASD repair, but future work will explore its feasibility and potential clinical utility in this setting.

Finally, the modified Harmony TPV-22 approach for this indication is currently limited to a small number of centers because its use is confined to a specific subset of anatomies in which commonly used balloon-expandable stents are not suitable. In this study, the focus was on the Harmony device as an initial step toward implementing physics-based simulation of self-expandable devices for SVASD repair. Future work will expand the device library to include additional commercially available devices, especially as the clinical landscape continues to evolve and more self-expandable options become available that can benefit from FEM. Similarly, future work will include a greater library of balloon-expandable stents used in geometric fitting. As device library grows, the underlying question of modeling and simulation will shift from feasibility of a device to identifying the optimal device for a given patient’s anatomy. Ultimately, this will support the development of a vendor-neutral framework for device comparison, while broadening the applicability of this tool to a greater patient population.

## Conclusion

SVASD with PAPVR entails complex, patient-specific anatomy creating a broad and evolving range of repair strategies. 3D modeling enhances pre-procedural planning of complex anatomies in pediatric and adult patients by assessing the feasibility of these novel transcatheter approaches, with ferumoxytol-enhanced CMR proving particularly effective for this purpose. Physics-informed computational simulations offer a powerful extension of these modeling efforts, with the potential to inform intervention. As imaging techniques and computational methods continue to evolve, model-guided pre-procedural planning has strong potential to enhance repair strategy and broaden applicability of transcatheter repair for SVASD/PAPVR.

**Declaration of Interests**:

Dr. Gillespie has served as a consultant and proctor for Medtronic. All other authors do not have any disclosures to report.

**Figures:**

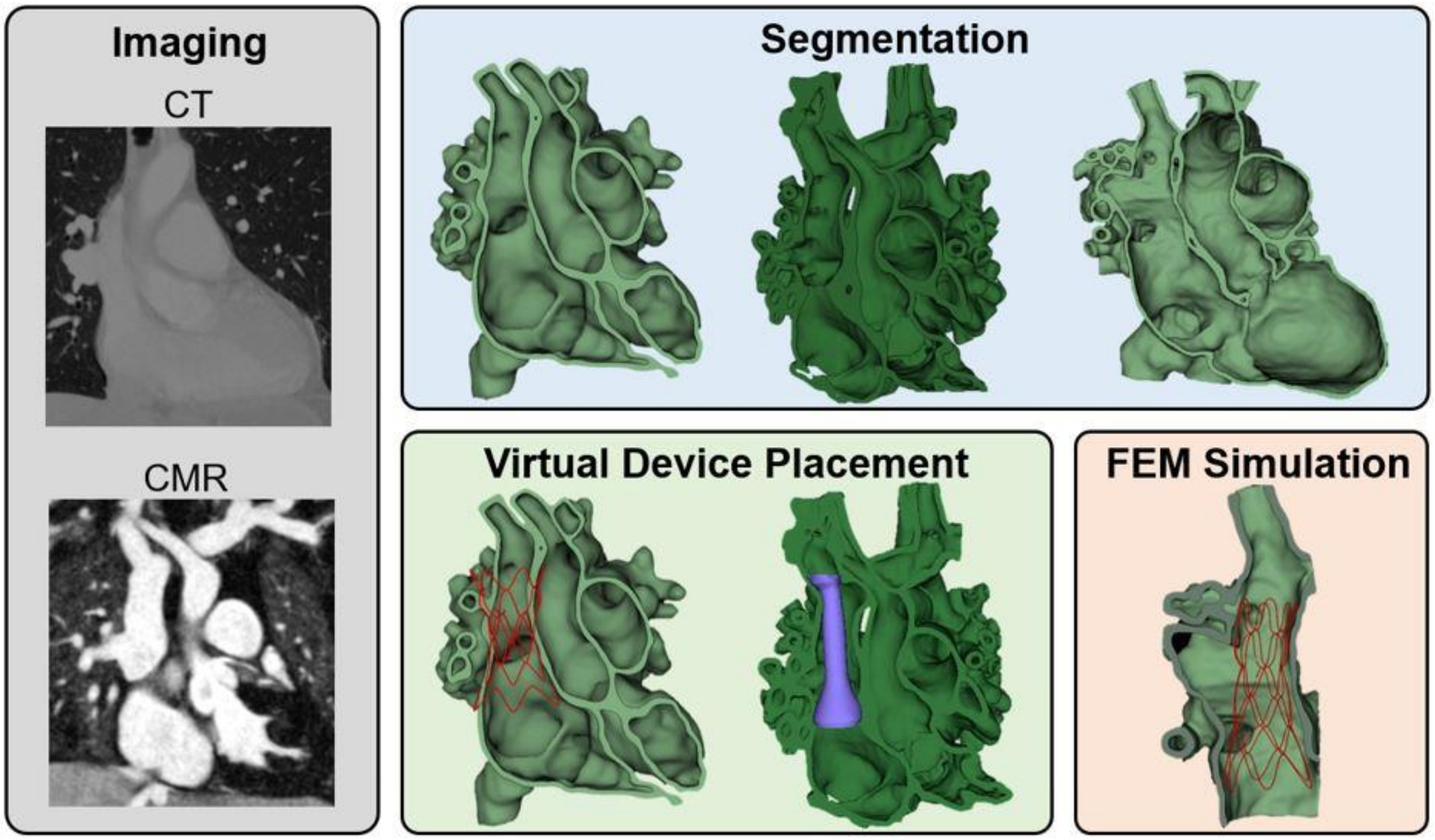

**Central Illustration:** Overview of patient-specific modeling and device placement for SVASD/PAPVR cases.

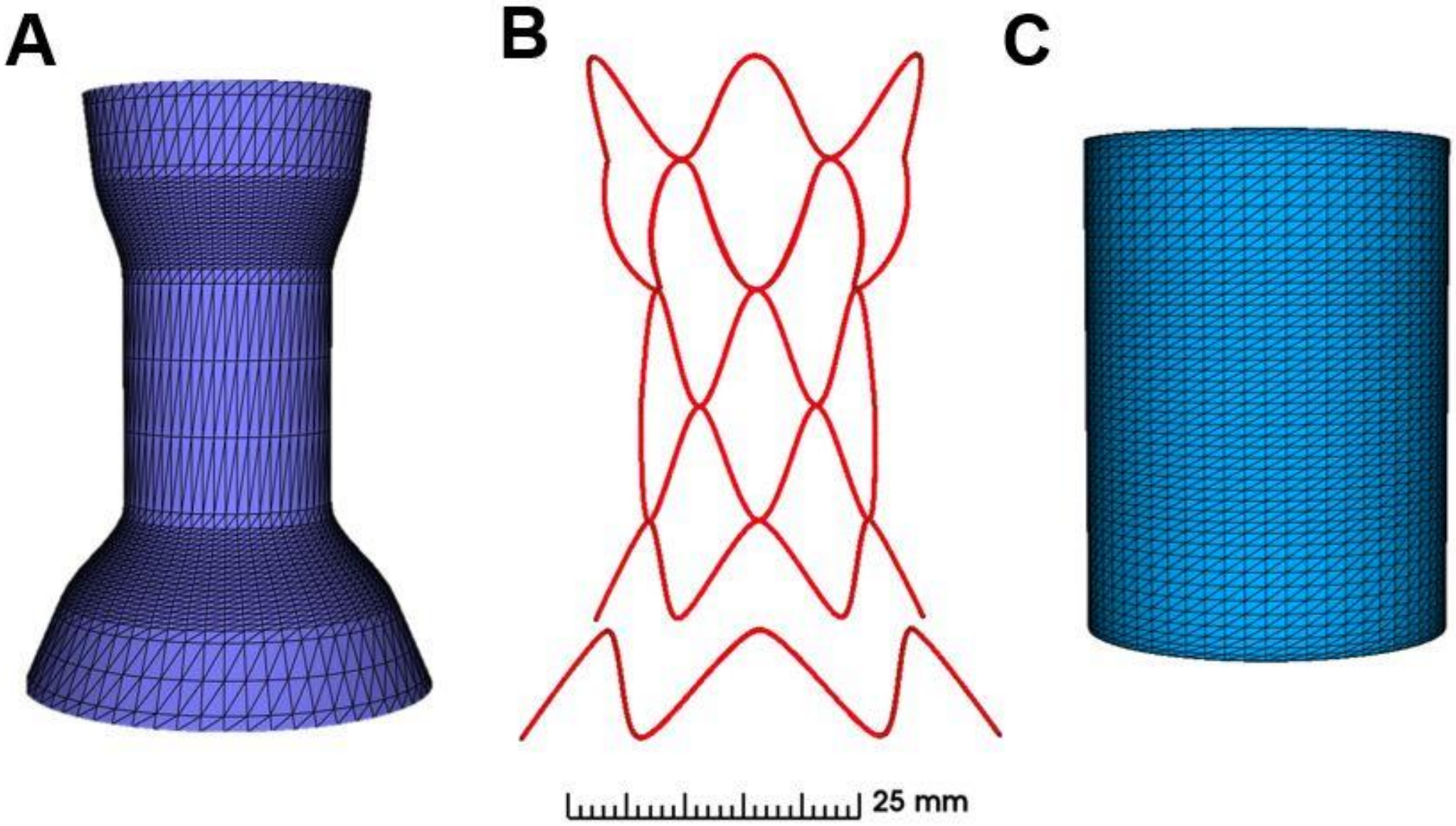

**Figure 1, Device Model Library:** Devices available in Cardiac Device Simulator module in SlicerHeart A) Deformable stent mesh; B) Harmony TPV22; C) Cylindrical CP Stent representation

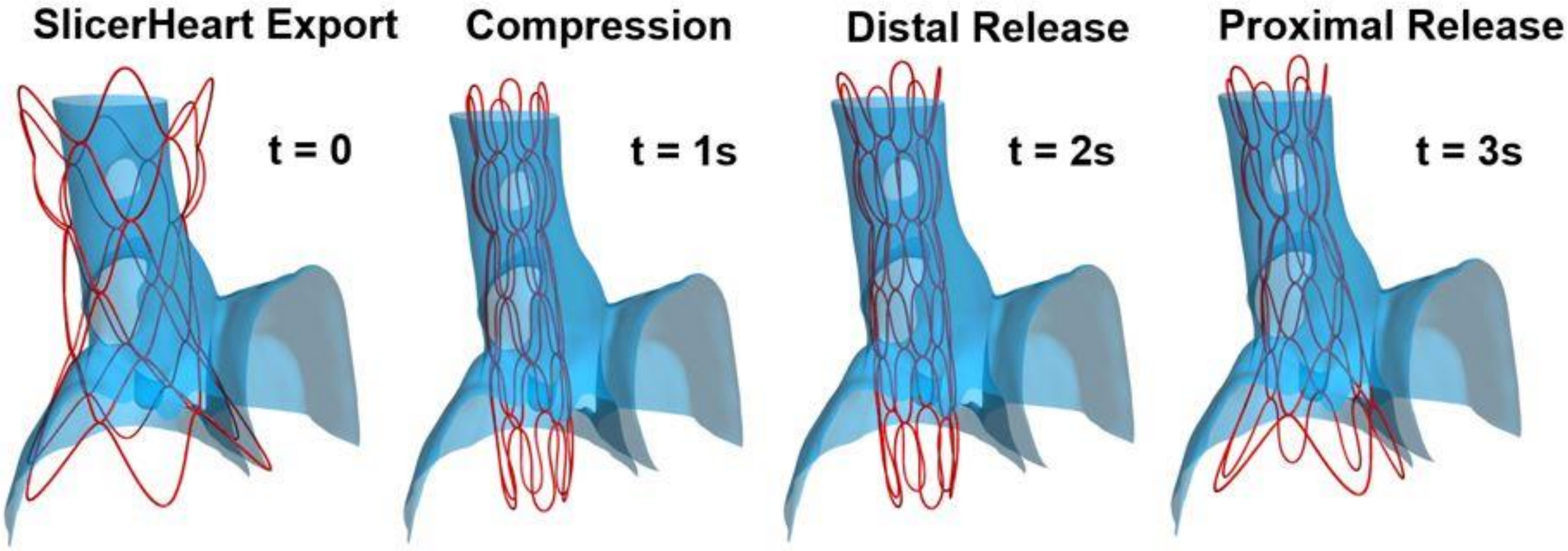

**Figure 2, Staged Stent Deployment in FEBio:** Display of stent deformation through compression and staged release.

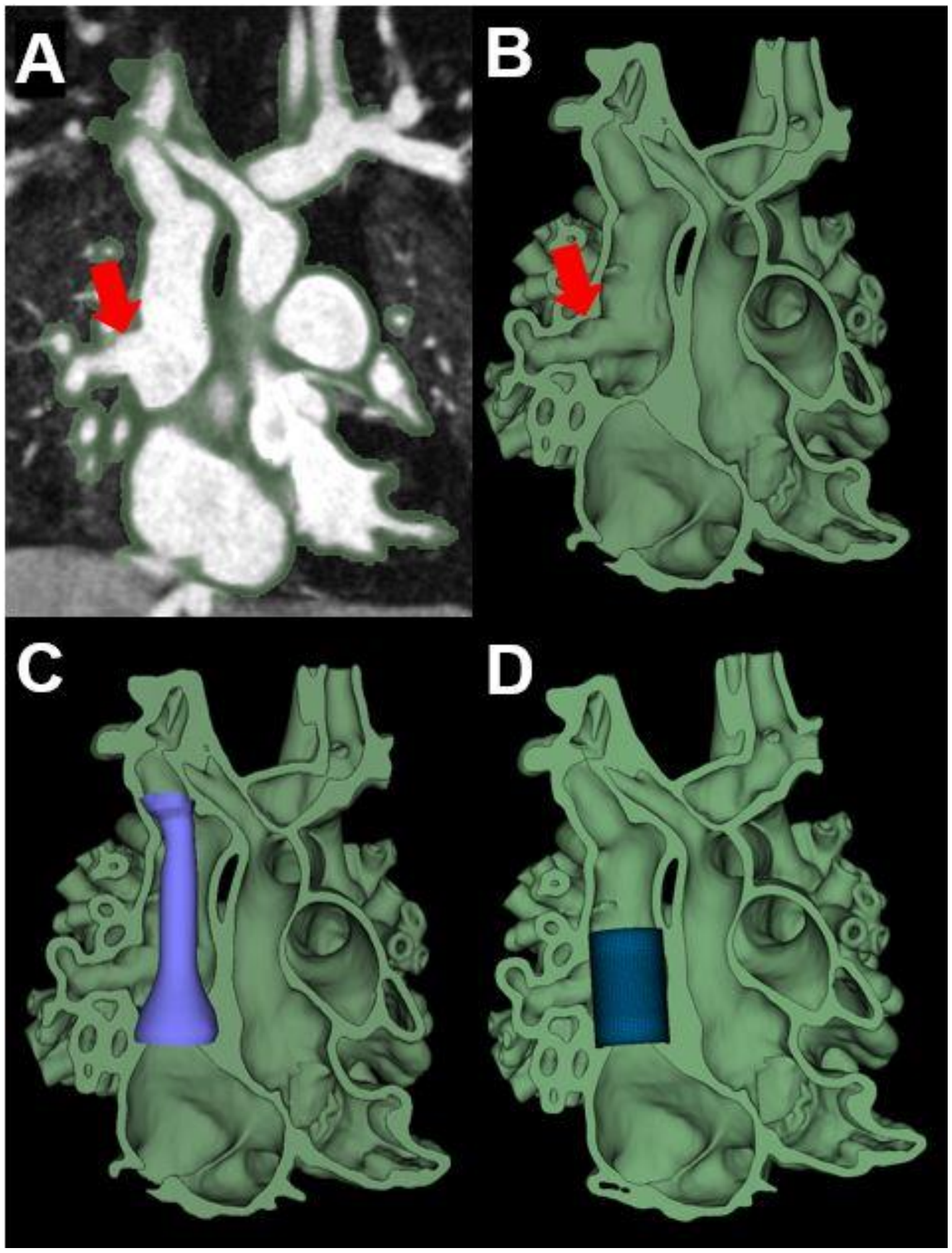

**Figure 3, Patient 1 Imaging and Modeling:** Imaging and modeling from CMR imaging of Patient 1 in the coronal view showing PAPVR (arrow) in panels A and B. Segmented models with placement of the custom deformable stent and the cylindrical CP stent using SlicerHeart are shown in panels C and D respectively. Additional imaging of this patient is demonstrated in Supplementary Figure S1 and Video 2.

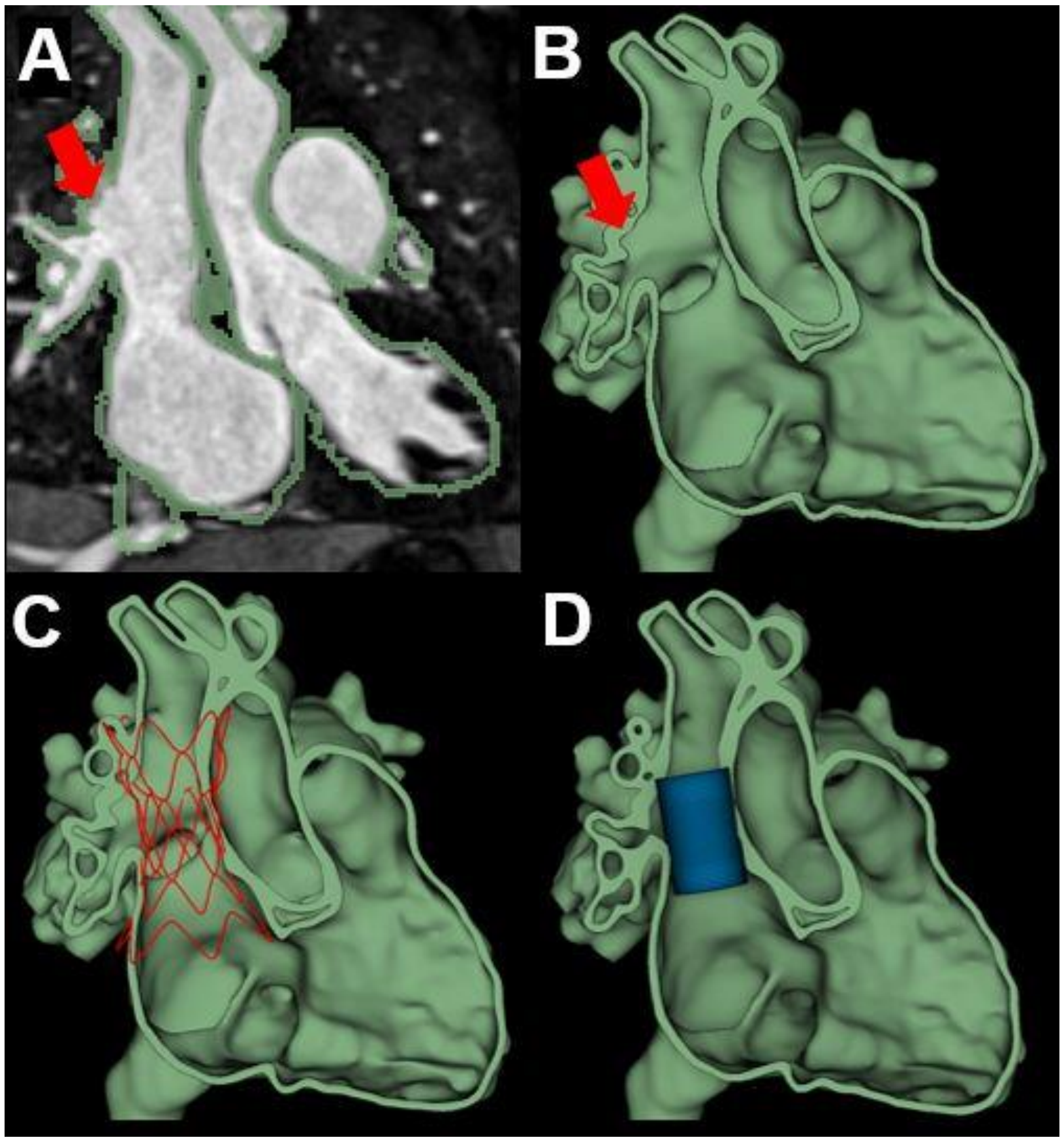

**Figure 4, Patient 2 Imaging and Modeling:** Imaging and modeling from CMR imaging of Patient 2 in the coronal view) showing PAPVR (arrow) in panels A and B. Segmented models with placement of unconstrained TPV22 and cylindrical CP stent using SlicerHeart are shown in panels C and D respectively. Additional imaging of this patient is demonstrated in Supplementary Figure S1 and Video 3.

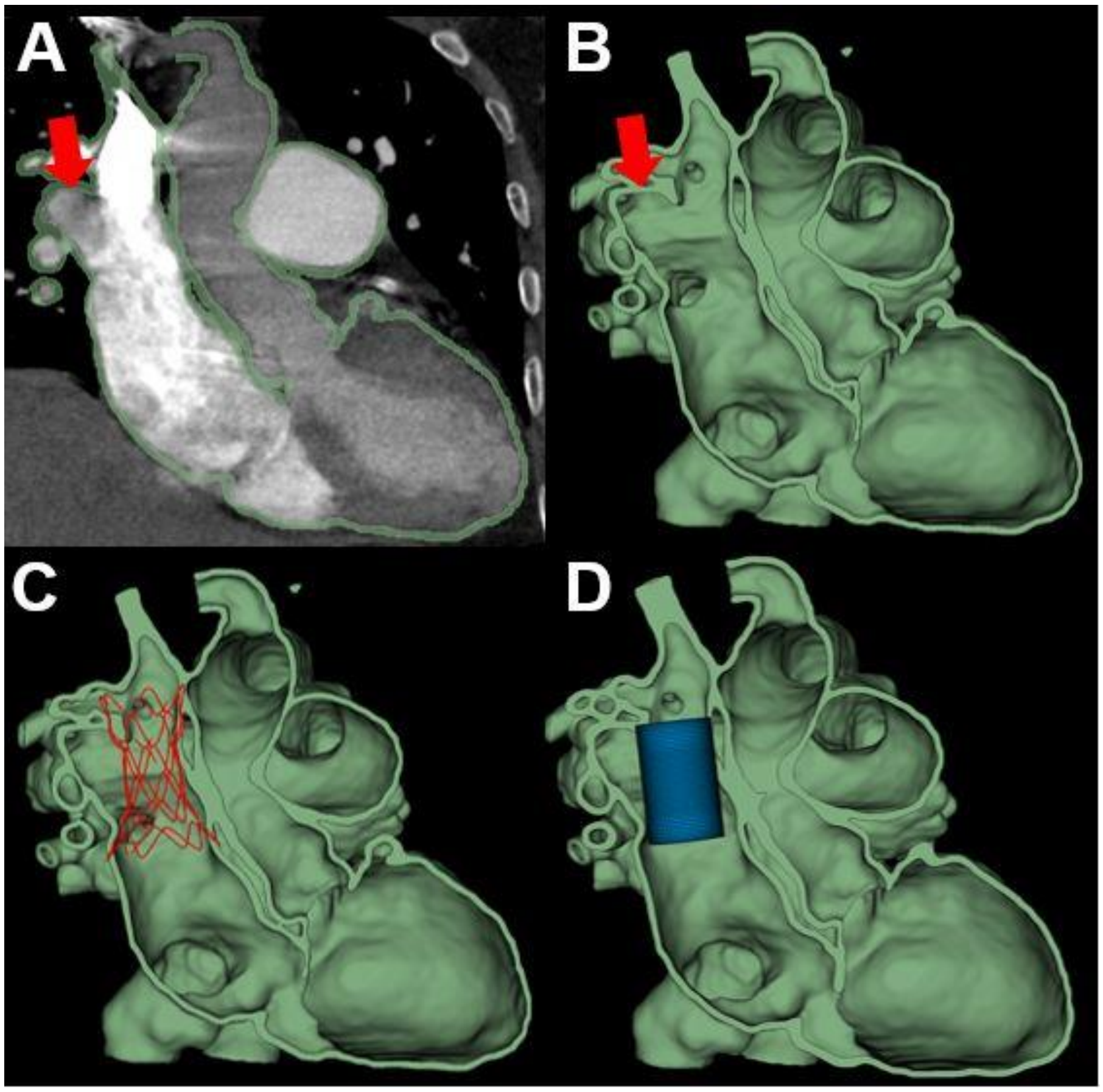

**Figure 5, Patient 3 Imaging and Modeling:** Imaging and modeling from CT imaging of Patient 3 in the coronal sagittal view showing PAPVR (arrow) in panels A and B. Segmented models with placement of unconstrained TPV22 and cylindrical CP stent using SlicerHeart are shown in panels C and D respectively. There is significant beam hardening artifact and the anomalous pulmonary vein is difficult to appreciate (Panel A). Additional imaging of this patient is demonstrated in Supplementary Figure S1 and Video 4.

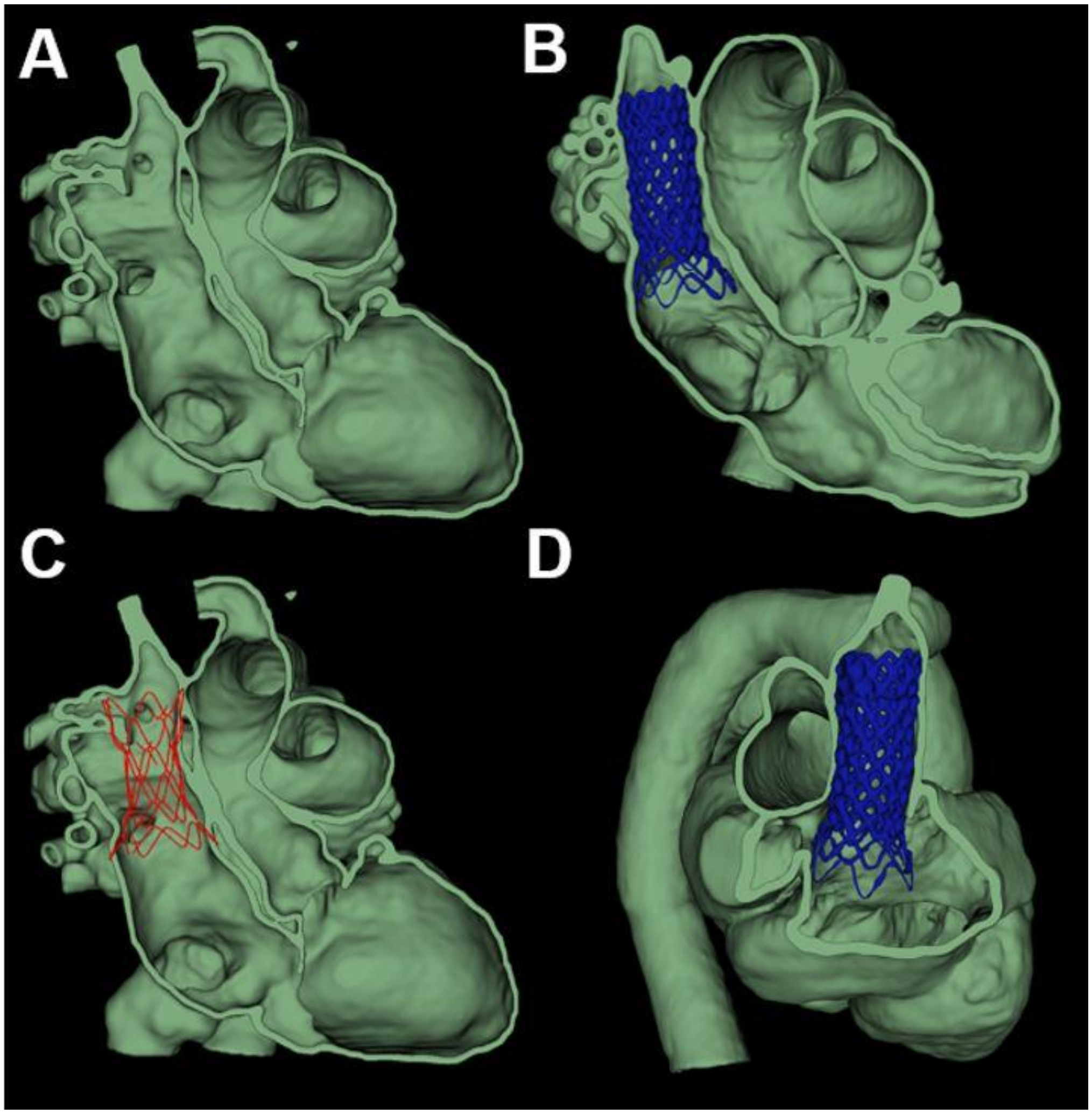

**Figure 6, Patient 3 Post-Procedural Modeling:** Pre- and post-procedural modeling for Patient 3. Panels A and C show pre-procedure segmentation with stent placement in the coronal view with comparison to post-procedure modeling shown in panels B (coronal) and D (sagittal).

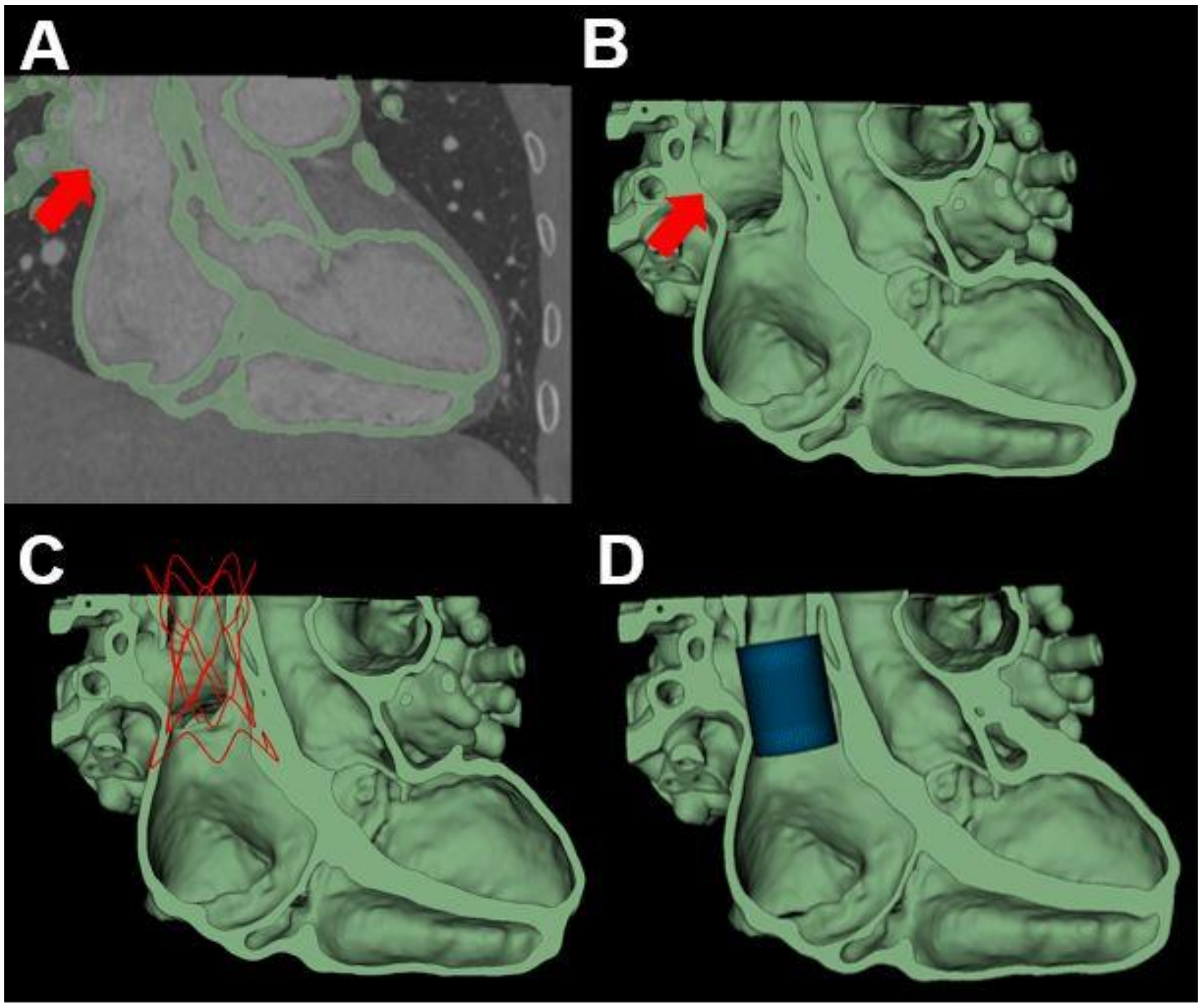

**Figure 7, Patient 4 Imaging and Modeling:** Imaging and modeling from delayed phase CT imaging of Patient 4 in the coronal view showing PAPVR (arrow) in panels A and B. Segmented models with placement of unconstrained TPV22 and cylindrical CP stent using SlicerHeart are shown in panels C and D respectively.  Extent of modeling was limited by z-axis acquisition of CT scan. Additional imaging of this patient is demonstrated in Supplementary Figure S1 and Video 5.

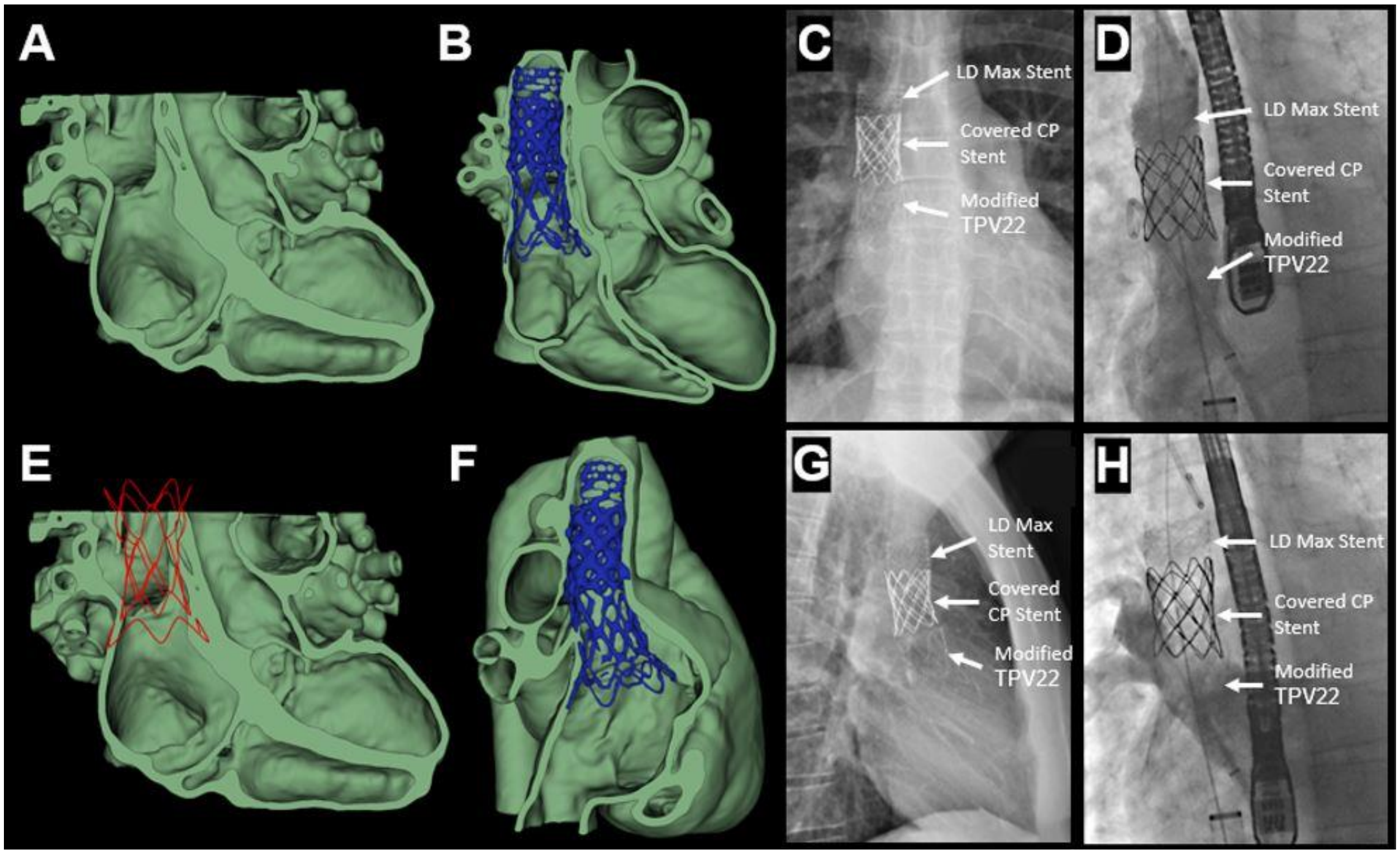

**Figure 8, Patient 4 Post-Procedural Imaging and Modeling:** Pre- and post-procedural modeling and imaging for Patient 4. Panels A and E show pre-procedure segmentation with stent placement in the coronal view with comparison to post-procedure modeling shown in panels B (coronal) and F (sagittal). Post procedure chest radiograph is shown in panels C and G. Unobstructed systemic (Panel D) and pulmonary venous return (Panel H) is shown from post-procedure angiography.

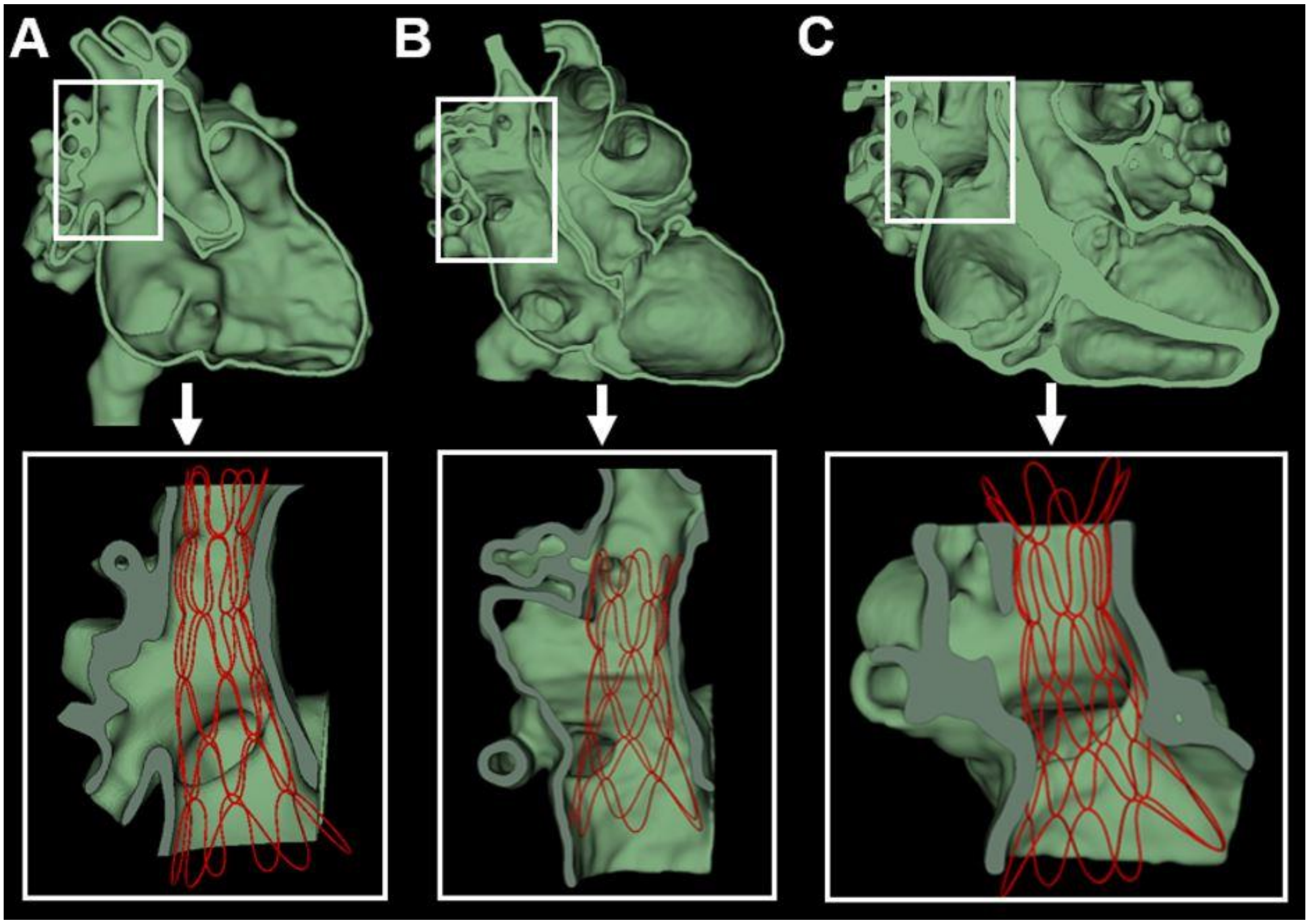

**Figure 9, Simulation Results in Patient Cases:** Deformed stent in clinical case models. Patient specific segmentations cropped for FEM simulation. A) Patient 2; B) Patient 3; C) Patient 4, extent of modeling Patient 4 was limited by z-axis acquisition of CT scan.

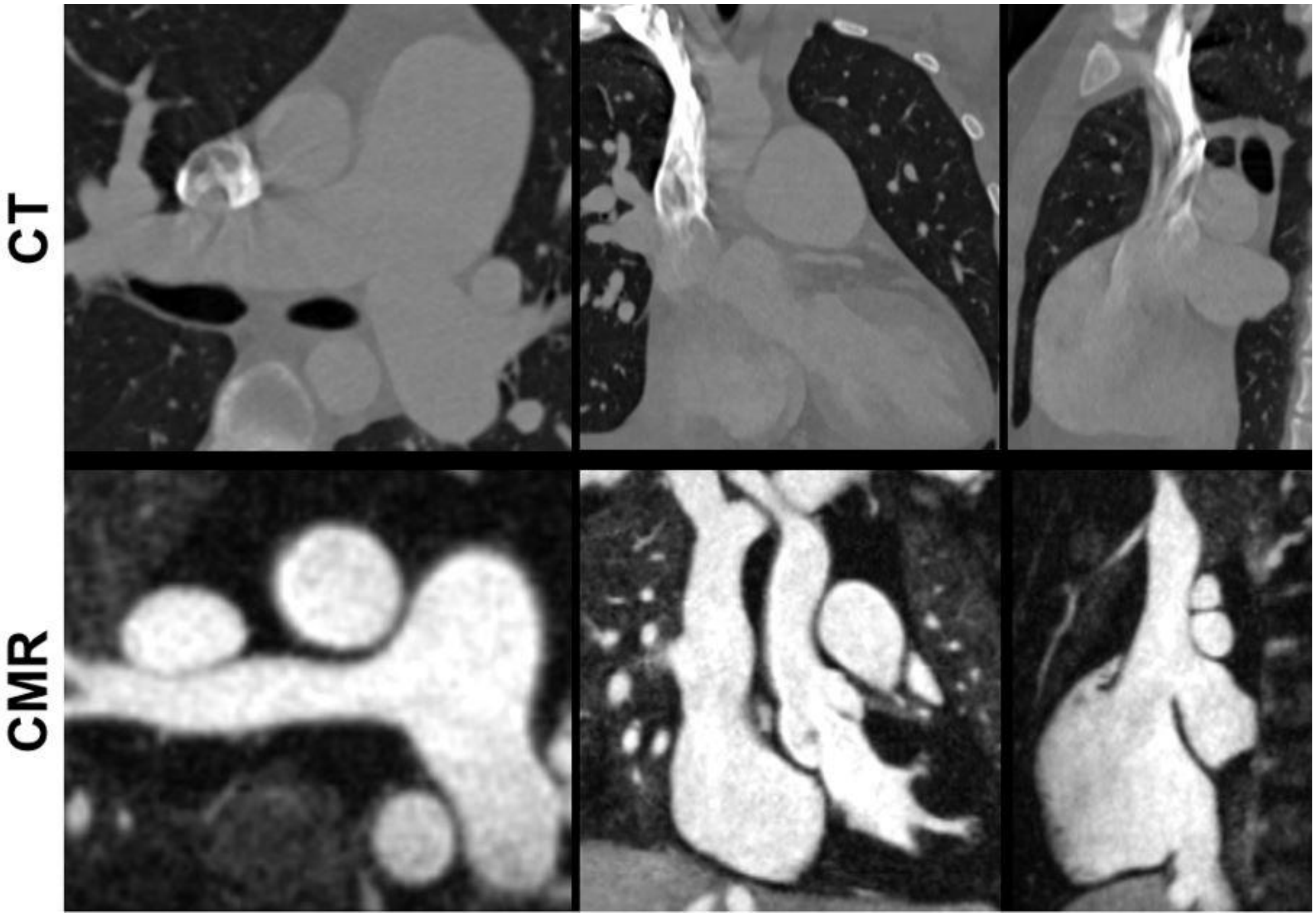

**Figure 10, CMR and CT Comparison Example:** Comparison of CT imaging from one patient (top row) and CMR imaging from another (bottom row), shown in axial, coronal, and sagittal planes respectively, highlighting beam hardening artifact on CT scan and unequal opacification of vascular structures.

# Videos

**Video 1,** Demonstration of workflow of the Foreshortening Device Simulator module

**Video 2,** Imaging and Modeling for Patient 1

**Video 3,** Imaging and Modeling for Patient 2

**Video 4,** Imaging and Modeling for Patient 3

**Video 5,** Imaging and Modeling for Patient 4

**Video 6,** Demonstration of FEM Simulated Stent Deployment in Patient Cases

# Supplementary Material

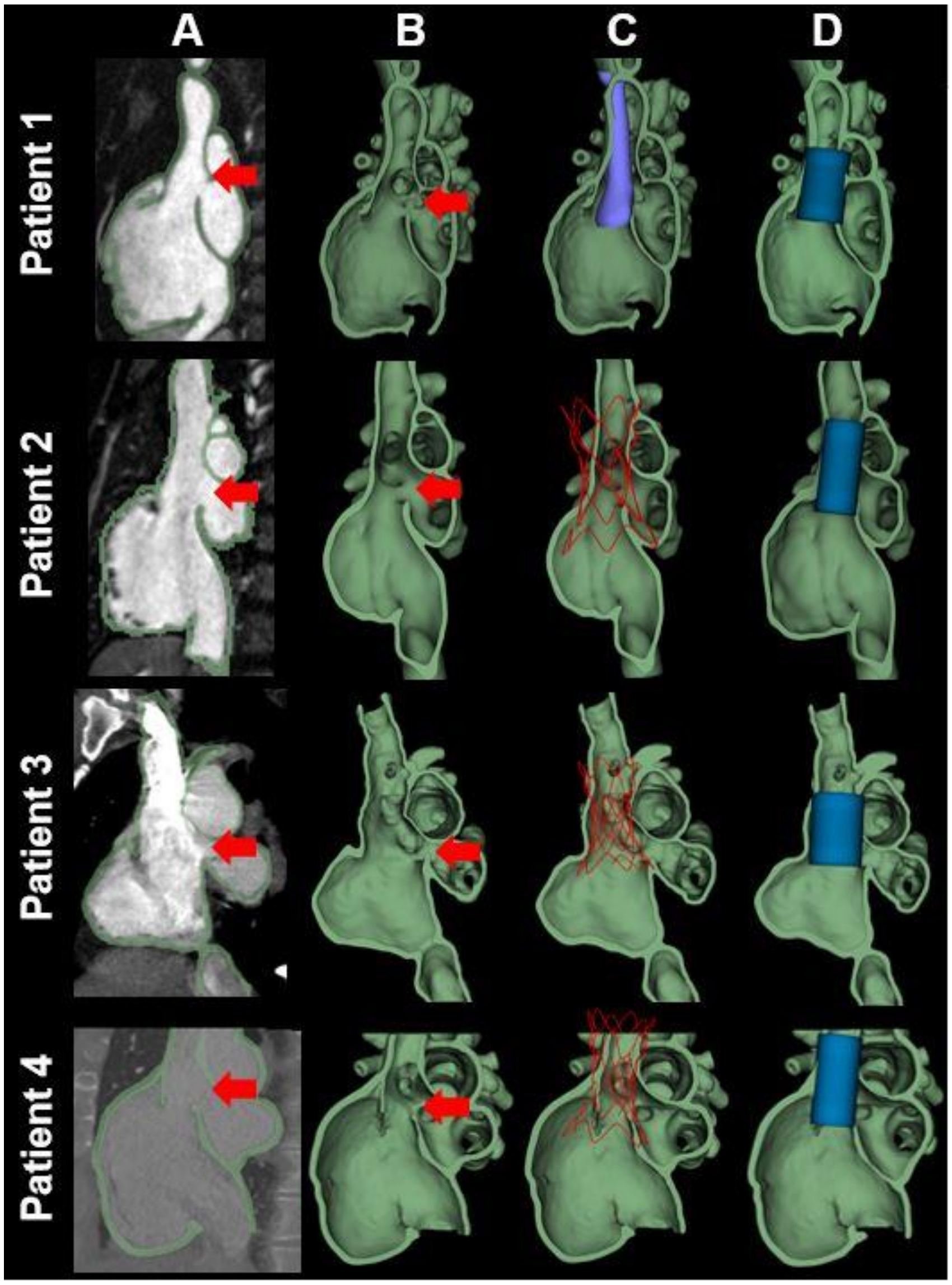

**Supplemental Figure S1, Sagittal Views of all Patient Modeling,** Sagittal views for imaging (Column A) and modeling (Column B) with SVASD denoted by red arrow. Column C shows modeling with placement of custom deformable stent or unconstrained modified TPV-22 and Column D shows modeling with cylindrical CP stent placement.

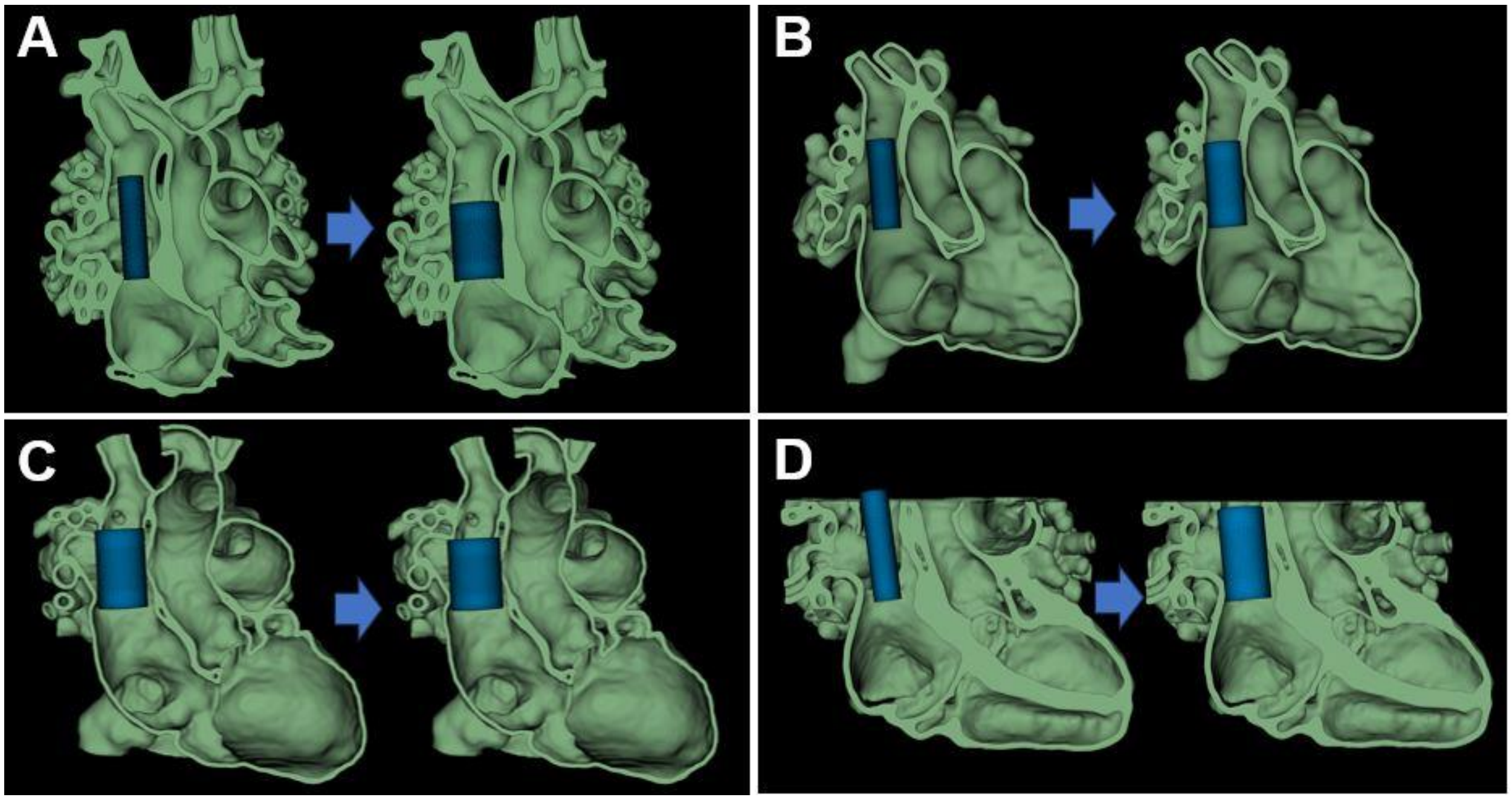

**Supplemental Figure S2**, **Foreshortening Device Simulator Module,** Demonstration of CP stent foreshortening using the Foreshortening Device Simulator module in SlicerHeart for each patient case. Patient 1 (panel A) was modeled with an 8-zig, 5cm CP stent that was expanded in diameter from 12mm to 23mm and was foreshortened from 47.1mm to 35.2mm. Patient 2 (panel B) was modeled with an 8-zig, 3.9cm CP stent that was expanded in diameter from 12mm to 16mm and was foreshortened from 37.1mm to 34.8mm. Patient 3 (panel C) was modeled with a 10-zig, 5cm CP stent that was expanded in diameter from 26mm to 28mm and was foreshortened from 41mm to 37.1mm. and Patient 4 (D) was modeled with an 8-zig, 5cm CP stent that was expanded in diameter from 12mm to 20mm and was foreshortened from 47.1mm to 39.6mm.

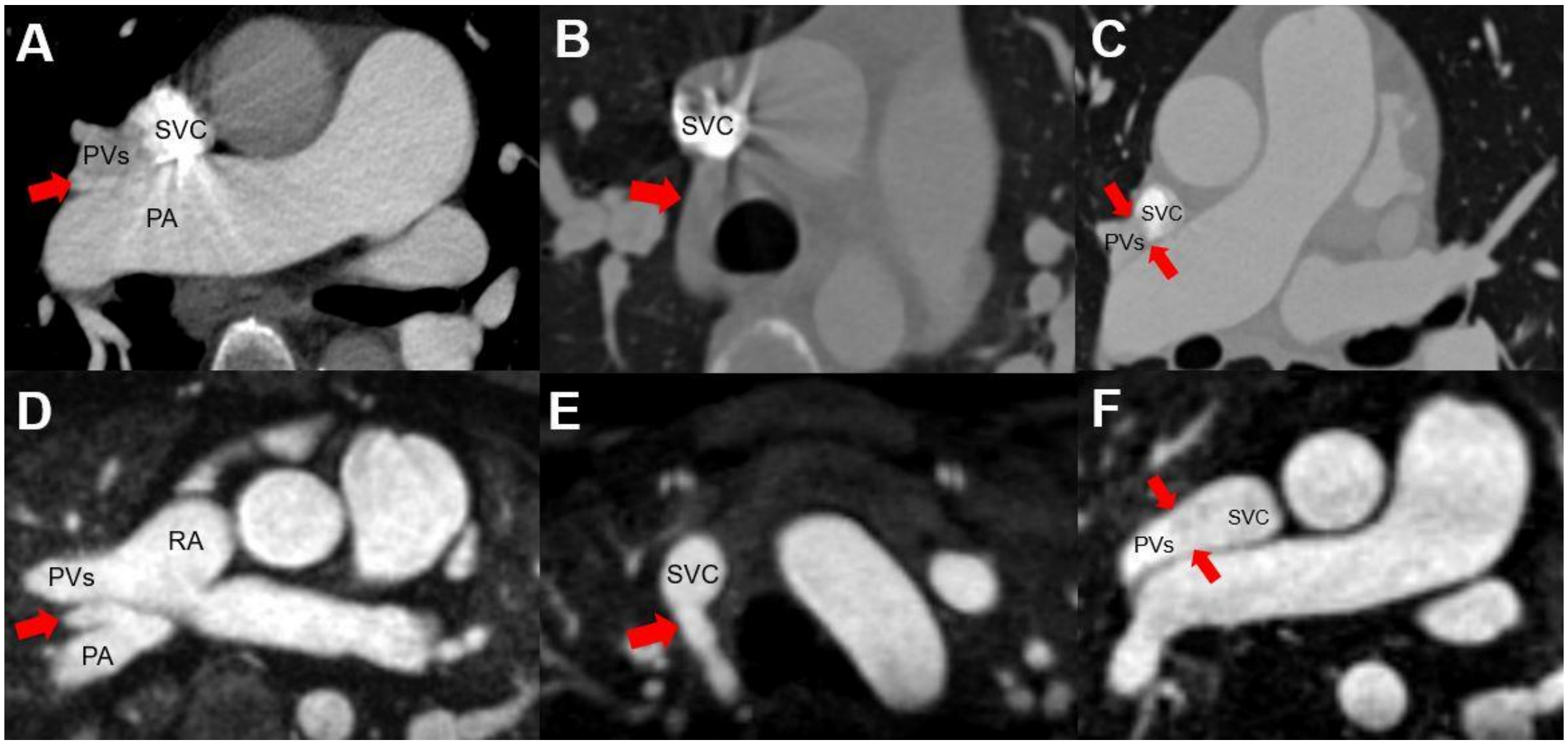

**Supplemental Figure S3, Specific Challenges in Visualizing Complex Anatomy in CT:** Demonstration of challenges in showing anatomy using CT versus CMR imaging. A) A small pulmonary artery branch is difficult to differentiate from adjacent PVs on CT, whereas D) CMR demonstrates a clearer vessel boundary; B) Visualization of the azygos vein is limited in CT due to its proximity to the beam-hardening artifact in the SVC, but is homogenous in E) CMR; C) Anomalous PV drainage into the SVC is challenging to identify in CT given differences in opacification, but is easier to appreciate using CMR (Panel F).